%% file: main.tex
\documentclass[sigplan,screen,nonacm,balance]{acmart}
\usepackage{tikz}
\definecolor{fzblue}{RGB}{23,84,120}
\definecolor{fzmid}{RGB}{104,152,180}
\definecolor{fzpale}{RGB}{223,236,244}
\definecolor{fzamber}{RGB}{176,94,20}
\definecolor{fzamberpale}{RGB}{252,235,214}
\definecolor{fzteal}{RGB}{17,105,92}
\definecolor{fztealpale}{RGB}{219,240,235}
\definecolor{fzviolet}{RGB}{104,62,138}
\definecolor{fzvioletpale}{RGB}{235,228,244}

\begin{document}

\title[Coverage-Directed Compilation-Error Data]%
      {FuzzLang: Coverage-Directed Acquisition of
       Paired Compilation-Error Data}

\author{Baodi Shan}
\email{bshan@cs.stonybrook.edu}
\affiliation{%
  \institution{Stony Brook University}
  \city{Stony Brook}
  \state{New York}
  \country{USA}
}

\author{Barbara Chapman}
\email{barbara.chapman@stonybrook.edu}
\affiliation{%
  \institution{Stony Brook University}
  \city{Stony Brook}
  \state{New York}
  \country{USA}
}

\author{Johannes Doerfert}
\email{jdoerfert@llnl.gov}
\affiliation{%
  \institution{Lawrence Livermore National Laboratory}
  \city{Livermore}
  \state{California}
  \country{USA}
}

\renewcommand{\shortauthors}{Shan et al.}

\begin{abstract}
\input{sections/abstract}
\end{abstract}


\setlength{\emergencystretch}{1em}
\maketitle
\setlength{\emergencystretch}{0pt}

\input{sections/introduction}
\input{sections/background}
\input{sections/overview}
\input{sections/construction}
\input{sections/generation}
\input{sections/implementation}
\input{sections/evaluation}
\input{sections/limitations}
\input{sections/related}
\input{sections/conclusion}

\begin{acks}
This work was performed under the auspices of the U.S. Department of Energy by
Lawrence Livermore National Laboratory under Contract DE-AC52-07NA27344
(LLNL-CONF-2025347). This manuscript has been partially co-authored by Lawrence
Livermore National Security, LLC under Contract No.\ DE-AC52-07NA27344 with the
U.S. Department of Energy. The United States Government retains, and the
publisher, by accepting the article for publication, acknowledges that the
United States Government retains a non-exclusive, paid-up, irrevocable,
world-wide license to publish or reproduce the published form of this
manuscript, or allow others to do so, for United States Government purposes.
\end{acks}

\balance
\bibliographystyle{ACM-Reference-Format}
\bibliography{fuzzlang}

\end{document}

%% file: sections/abstract.tex
Compilation-error data collected from submissions and repository histories
can omit diagnostic kinds needed for training and evaluation. Acquiring
examples of a specified missing kind requires both a failure that triggers it
and a compiling reference.

We present \textsc{FuzzLang}, a method for coverage-directed acquisition of
paired compilation-error data through source mutation. An instrumented Clang
supplies a diagnostic catalogue, observed labels, and a compilation oracle.
Coverage gaps guide operator development, source selection, and compilation
configurations. Mutations rewrite existing source constructs, and each retained
failure is paired with its compiling origin and the edits that produced it.

Using a registry of 364 operators, we constructed 146{,}512 records from C and
C++ sources. Coverage increased from 694 diagnostics in the initial pool to
910 of 2{,}657 in-scope error diagnostics in the release. Every corrected
program was recompiled before release. Independent rechecks covered
5{,}563 distinct released records: all origins compiled, all mutated sides
failed, and every selected diagnostic reappeared. Records distinguish one-site, multi-site, and multi-fault repairs.
As a repair use case, fine-tuning a 4B-parameter model on 4{,}000 records raises
compilation success from 35 to 192 of 508 diagnostic-family-held-out instances.
In a separate comparison with matched sampling by shape, language, and length,
training sets covering 43 and 593 primary diagnostics average 28.1\% and 36.7\%
compilation success across three paired seeds, each comparison significant
($p<0.001$), with similar JSON validity.

%% file: sections/introduction.tex
\section{Introduction}
\label{sec:intro}

Compilation-error datasets determine which failures a repair system can learn
from and an evaluation can test. Existing corpora collect student submissions
\cite{gupta2017deepfix,ahmed2018tracer,ahmed2019tegcer,orvalho2024cpack} or
failing repository revisions. Their coverage depends on the available programs
and failures. Recompiling DeepFix's 6{,}978 failing C submissions yields 99
diagnostic kinds; just three kinds account for half the first errors
(Figure~\ref{fig:distribution}). Introductory C programs cannot exercise C++
features such as classes and template deduction.

Repository CI histories provide natural C/C++ failures~\cite{li2026combench},
but usable pairs require recovering build environments, locating developer
fixes, and separating repairs from unrelated changes. Even a reproducible
collection cannot supply kinds absent from its history. Coverage-directed
construction complements collection by targeting specified diagnostics while
retaining a known compiling reference.

\textsc{FuzzLang} acquires paired compilation-error data through source
mutation. The compiler catalogue identifies missing diagnostics; mutations of
compiling sources supply candidate failures; recompilation determines which
targets were reached. A developer investigates trigger evidence and implements
operators for suitable source contexts. The system applies them across source
pools and retains failures with their compiling origins, observed diagnostics,
and edits. Section~\ref{sec:generation:adjudication} follows a C++ class mutation
from its target condition to retained records, including non-target outcomes.

An instrumented Clang provides diagnostic identities and a catalogue of
3{,}891 declared errors. The study excludes invocation, infrastructure, and
out-of-scope dialect diagnostics, leaving 2{,}657
(\S\ref{sec:overview:denominator}). Missing identities guide operator, source,
and compilation-configuration development. A locality constraint restricts
mutations to existing constructs and material, with explicit rename and
literal-typo exceptions (\S\ref{sec:overview:invariant}). Recorded edits
distinguish one-site, multi-site, and multi-fault tasks and allow reference
restoration to be checked against the model's permitted output region.

Using thirteen open-source projects and introductory assignments, FuzzLang
produces 146{,}512 records. The registry grew from 187 to 364 operators, while
coverage rose from 694 in the initial pool to 910 in the retained release.
Every corrected program was recompiled; rechecks covering 5{,}563 distinct
released records confirmed compiling origins and selected diagnostic presence (\S\ref{sec:dataset}).

The data also supports diagnostic-family and project holdouts, nested training
sets, and fixed-size shape mixtures (\S\ref{sec:eval}). Training a fixed 4B
learner on 4{,}000 records raises compilation success from 35 to 192 of 508
family-held-out instances. With 4{,}000-record samples matched by shape, language, and length, sets with
43 and 593 primary diagnostics average 142.7 and 186.7 repairs across
three paired seeds (each $p<0.001$)
(\S\ref{sec:eval:breadth}). Shape mixtures also shift success between tasks
under the stated window protocol.

\paragraph{Contributions.}
\begin{itemize}
  \item A coverage-directed data acquisition method that targets missing diagnostic
    kinds with reusable mutations and retains a compiling origin for every
    paired record (\S\S\ref{sec:overview} and~\ref{sec:generation}).
  \item A dataset of 146{,}512 compilation-error pairs covering 910 of 2{,}657
    in-scope Clang error diagnostics, with diagnostic labels, provenance
    isolation, and compilation validation (\S\ref{sec:dataset}).
  \item A specification of locality, diagnostic observation, and edit accounting
    that supports construction and selection of three repair shapes
    (\S\ref{sec:construction}).
  \item Evidence that broader diagnostic coverage improves repair of unseen
    diagnostic families under matched sampling. Training mixtures also change
    which errors the learner repairs (\S\ref{sec:eval}).
\end{itemize}

%% file: sections/background.tex
\section{Background and Motivation}
\label{sec:background}

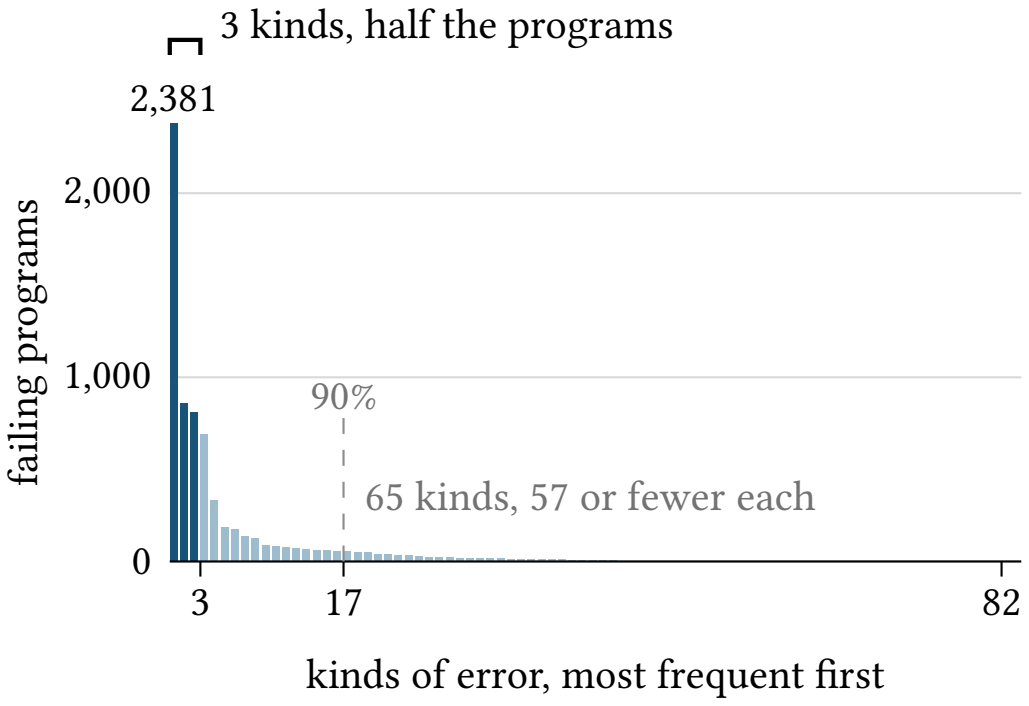
\begin{figure}[t]
\centering
\begin{tikzpicture}[x=0.88cm,y=1cm,font=\footnotesize]
  \draw[black!15] (0,0.000) -- (6.4,0.000);
  \node[left,inner sep=2pt] at (-0.05,0.000) {0};
  \draw[black!15] (0,1.218) -- (6.4,1.218);
  \node[left,inner sep=2pt] at (-0.05,1.218) {1,000};
  \draw[black!15] (0,2.436) -- (6.4,2.436);
  \node[left,inner sep=2pt] at (-0.05,2.436) {2,000};
  \fill[fzblue] (0.000,0) rectangle (0.058,2.900);
  \fill[fzblue] (0.077,0) rectangle (0.134,1.045);
  \fill[fzblue] (0.154,0) rectangle (0.211,0.991);
  \fill[fzmid!65] (0.230,0) rectangle (0.288,0.844);
  \fill[fzmid!65] (0.307,0) rectangle (0.365,0.407);
  \fill[fzmid!65] (0.384,0) rectangle (0.442,0.230);
  \fill[fzmid!65] (0.461,0) rectangle (0.519,0.217);
  \fill[fzmid!65] (0.538,0) rectangle (0.595,0.171);
  \fill[fzmid!65] (0.615,0) rectangle (0.672,0.158);
  \fill[fzmid!65] (0.691,0) rectangle (0.749,0.108);
  \fill[fzmid!65] (0.768,0) rectangle (0.826,0.100);
  \fill[fzmid!65] (0.845,0) rectangle (0.903,0.094);
  \fill[fzmid!65] (0.922,0) rectangle (0.980,0.086);
  \fill[fzmid!65] (0.999,0) rectangle (1.056,0.085);
  \fill[fzmid!65] (1.076,0) rectangle (1.133,0.077);
  \fill[fzmid!65] (1.152,0) rectangle (1.210,0.074);
  \fill[fzmid!65] (1.229,0) rectangle (1.287,0.072);
  \fill[fzmid!65] (1.306,0) rectangle (1.364,0.069);
  \fill[fzmid!65] (1.383,0) rectangle (1.441,0.063);
  \fill[fzmid!65] (1.460,0) rectangle (1.517,0.061);
  \fill[fzmid!65] (1.537,0) rectangle (1.594,0.049);
  \fill[fzmid!65] (1.613,0) rectangle (1.671,0.048);
  \fill[fzmid!65] (1.690,0) rectangle (1.748,0.041);
  \fill[fzmid!65] (1.767,0) rectangle (1.825,0.040);
  \fill[fzmid!65] (1.844,0) rectangle (1.902,0.033);
  \fill[fzmid!65] (1.921,0) rectangle (1.978,0.032);
  \fill[fzmid!65] (1.998,0) rectangle (2.055,0.030);
  \fill[fzmid!65] (2.074,0) rectangle (2.132,0.027);
  \fill[fzmid!65] (2.151,0) rectangle (2.209,0.024);
  \fill[fzmid!65] (2.228,0) rectangle (2.286,0.023);
  \fill[fzmid!65] (2.305,0) rectangle (2.362,0.022);
  \fill[fzmid!65] (2.382,0) rectangle (2.439,0.022);
  \fill[fzmid!65] (2.459,0) rectangle (2.516,0.021);
  \fill[fzmid!65] (2.535,0) rectangle (2.593,0.019);
  \fill[fzmid!65] (2.612,0) rectangle (2.670,0.019);
  \fill[fzmid!65] (2.689,0) rectangle (2.747,0.017);
  \fill[fzmid!65] (2.766,0) rectangle (2.823,0.017);
  \fill[fzmid!65] (2.843,0) rectangle (2.900,0.016);
  \fill[fzmid!65] (2.920,0) rectangle (2.977,0.015);
  \fill[fzmid!65] (2.996,0) rectangle (3.054,0.011);
  \fill[fzmid!65] (3.073,0) rectangle (3.131,0.009);
  \fill[fzmid!65] (3.150,0) rectangle (3.208,0.009);
  \fill[fzmid!65] (3.227,0) rectangle (3.284,0.009);
  \fill[fzmid!65] (3.304,0) rectangle (3.361,0.007);
  \fill[fzmid!65] (3.380,0) rectangle (3.438,0.006);
  \fill[fzmid!65] (3.457,0) rectangle (3.515,0.006);
  \fill[fzmid!65] (3.534,0) rectangle (3.592,0.006);
  \fill[fzmid!65] (3.611,0) rectangle (3.669,0.005);
  \fill[fzmid!65] (3.688,0) rectangle (3.745,0.005);
  \fill[fzmid!65] (3.765,0) rectangle (3.822,0.004);
  \fill[fzmid!65] (3.841,0) rectangle (3.899,0.004);
  \fill[fzmid!65] (3.918,0) rectangle (3.976,0.004);
  \fill[fzmid!65] (3.995,0) rectangle (4.053,0.004);
  \fill[fzmid!65] (4.072,0) rectangle (4.130,0.002);
  \fill[fzmid!65] (4.149,0) rectangle (4.206,0.002);
  \fill[fzmid!65] (4.226,0) rectangle (4.283,0.002);
  \fill[fzmid!65] (4.302,0) rectangle (4.360,0.002);
  \fill[fzmid!65] (4.379,0) rectangle (4.437,0.002);
  \fill[fzmid!65] (4.456,0) rectangle (4.514,0.002);
  \fill[fzmid!65] (4.533,0) rectangle (4.591,0.002);
  \fill[fzmid!65] (4.610,0) rectangle (4.667,0.001);
  \fill[fzmid!65] (4.687,0) rectangle (4.744,0.001);
  \fill[fzmid!65] (4.763,0) rectangle (4.821,0.001);
  \fill[fzmid!65] (4.840,0) rectangle (4.898,0.001);
  \fill[fzmid!65] (4.917,0) rectangle (4.975,0.001);
  \fill[fzmid!65] (4.994,0) rectangle (5.052,0.001);
  \fill[fzmid!65] (5.071,0) rectangle (5.128,0.001);
  \fill[fzmid!65] (5.148,0) rectangle (5.205,0.001);
  \fill[fzmid!65] (5.224,0) rectangle (5.282,0.001);
  \fill[fzmid!65] (5.301,0) rectangle (5.359,0.001);
  \fill[fzmid!65] (5.378,0) rectangle (5.436,0.001);
  \fill[fzmid!65] (5.455,0) rectangle (5.513,0.001);
  \fill[fzmid!65] (5.532,0) rectangle (5.589,0.001);
  \fill[fzmid!65] (5.609,0) rectangle (5.666,0.001);
  \fill[fzmid!65] (5.685,0) rectangle (5.743,0.001);
  \fill[fzmid!65] (5.762,0) rectangle (5.820,0.001);
  \fill[fzmid!65] (5.839,0) rectangle (5.897,0.001);
  \fill[fzmid!65] (5.916,0) rectangle (5.973,0.001);
  \fill[fzmid!65] (5.993,0) rectangle (6.050,0.001);
  \fill[fzmid!65] (6.070,0) rectangle (6.127,0.001);
  \fill[fzmid!65] (6.146,0) rectangle (6.204,0.001);
  \fill[fzmid!65] (6.223,0) rectangle (6.281,0.001);
  \draw (0,0) -- (6.4,0);
  \node[rotate=90,anchor=south] at (-0.78,1.45) {failing programs};
  \node[above,inner sep=1pt] at (0.029,2.900) {2{,}381};
  \foreach \x/\l in {0.230/3, 1.306/17, 6.252/82} {
    \draw (\x,0) -- (\x,-0.10) node[below,inner sep=2pt] {\l};
  }
  \draw[thick] (0,3.35) -- (0,3.45) -- (0.230,3.45) -- (0.230,3.35);
  \node[above right,inner sep=2pt] at (0.290,3.32) {3 kinds, half the programs};
  \draw[dashed,black!45] (1.306,0) -- (1.306,0.95);
  \node[above,inner sep=2pt,black!55] at (1.306,0.93) {90\%};
  \node[right,inner sep=2pt,black!55] at (1.38,0.42)
    {65 kinds, 57 or fewer each};
  \node[below] at (3.2,-0.52) {kinds of error, most frequent first};
\end{tikzpicture}
\caption{The first compilation error of each of DeepFix's 6{,}978 failing
  programs~\cite{gupta2017deepfix}, recompiled with the pinned Clang: one bar for
  each of the 82 kinds that occur as a program's first error. Counted over every
  reported error instead, the corpus reaches 99 kinds; Clang declares 3{,}891.}
\Description{A descending bar chart of first-error counts across 82 diagnostic kinds in 6,978 DeepFix programs. The three most frequent kinds account for half the programs, and the first 17 account for 90 percent.}
\label{fig:distribution}
\end{figure}

\subsection{Diagnostic Measurement and Paired Data}

Diagnostic identities link observed failures to a compiler catalogue. Other
task representations include TEGCER's 212 error-repair classes from about
15{,}000 student pairs~\cite{ahmed2019tegcer} and DeepFix's token-level repair
actions~\cite{gupta2017deepfix}. Collected failures can be paired with later
accepted submissions and checked by recompilation~\cite{yasunaga2020drrepair},
but these pairs may contain unrelated revisions. In the introductory corpus
used below~\cite{orvalho2024cpack}, the nearest compiling submission by the same
author differs by 44 characters at the median and 341 at the ninetieth
percentile. Constructing a failure from a compiling origin instead records
its exact reference edits.

\subsection{The Distribution of Compilation Errors}
\label{sec:background:dist}

DeepFix has 6{,}978 failing C submissions~\cite{gupta2017deepfix}.
All fail under the pinned compiler. Their first errors span 82 diagnostics:
3 account for half the programs, 17 for 90\%, and the remaining 65 occur in
at most 57 programs each (Figure~\ref{fig:distribution}). Across all reports,
99 kinds occur. The undeclared-variable diagnostic contributes 15{,}978 of
27{,}471 reports (58.2\%).

The second corpus contains 243 failing submissions from a different
introductory course~\cite{orvalho2024cpack}. Their first errors span 44
diagnostic kinds, with 7 accounting for half the programs and 26
for 90\%. Counting all 586 reported errors yields 54 distinct kinds.

Both corpora concentrate on few diagnostics, consistent with observations
across 37 million student compilations~\cite{altadmri2015}. Source constructs
limit coverage: introductory C cannot exercise template deduction. Construction
can supply specified failure conditions with known reference edits, while
collection supplies evidence of naturally occurring mistakes. Neither these
counts nor FuzzLang's constructed distribution establish the frequency of
C++ developer errors.

%% file: sections/overview.tex
\section{Overview}
\label{sec:overview}

The unit of the dataset is a triple: a source file that compiles, a mutated version
of that file, and the diagnostics reported for the mutation. Figure~\ref{fig:record} is one
such record in full: a division is replaced by a remainder operation. The record stores the compiling origin, mutation, and observed diagnostic
together.

\begin{figure}[t]
\small
\emph{(a) A source file that compiles.}
\begin{verbatim}
 1  #include <stdio.h>
 2  int main()
 3  {
 4      int n;
 5      int i = 0;
 6      float a;
 7      float media = 0;
 8      scanf("%d\n", &n);
 9      while (i < n){
10          scanf("%f\n", &a);
11          media += a;
12          i += 1;}
13      media = media / n;
14      printf("%.2f\n", media);
15      return 0;
16  }
\end{verbatim}
\emph{(b) Mutation of the existing division operator.}
\begin{verbatim}
line 13:   media = media / n;
      ->   media = media % n;
operator:  wrong_binary_operator
site kind: BINARY_OPERATOR
\end{verbatim}

\emph{(c) Observed compiler diagnostic.}
\begin{verbatim}
ex08.c:13:16: error: invalid operands to
    binary expression ('float' and 'int')
DiagID: 5339
name:   err_typecheck_invalid_operands
\end{verbatim}

\caption{A paired record with its compiling origin, mutation, and observed
  diagnostic. The last two lines identify the diagnostic: the number
  is emitted by the instrumented Clang, the name is its entry in the pinned
  catalogue. Line numbers are added here; the file is tab-indented,
  which puts column 16 on the operator.}
\Description{A compiling C program computes an average. Replacing division with remainder on line 13 produces an invalid-operands error for float and int. The record includes the mutation operator and the diagnostic number and name.}
\label{fig:record}
\end{figure}

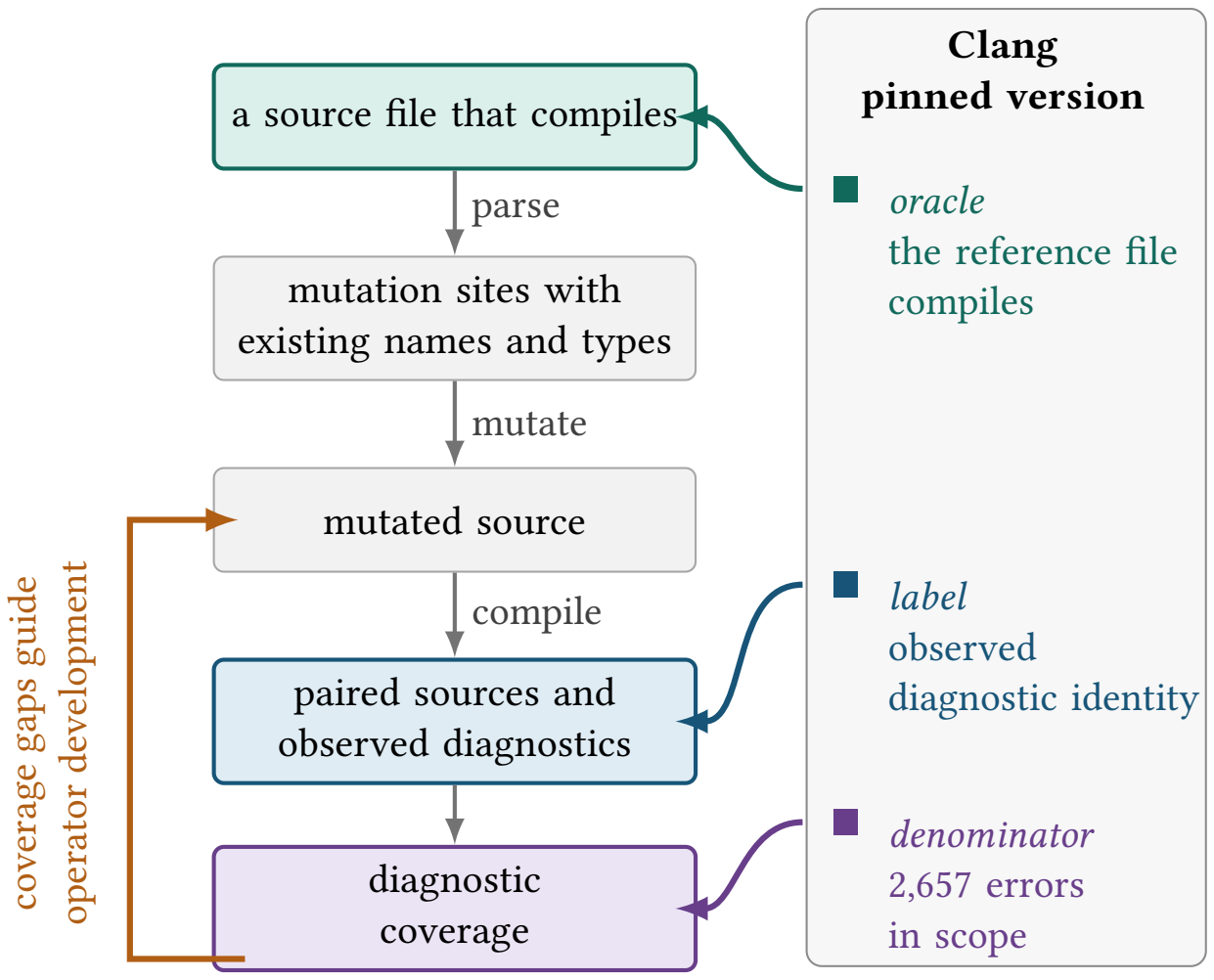
\begin{figure}[t]
\centering
\resizebox{\columnwidth}{!}{%
\begin{tikzpicture}[x=0.94cm,y=1cm,font=\footnotesize,
  ours/.style={draw=black!35,fill=black!5,rounded corners=2pt,align=center,
               text width=3.1cm,inner sep=3.5pt,minimum height=0.72cm},
  flow/.style={-latex,thick,black!55},
  act/.style={-latex,line width=1.2pt}]
  \draw[fill=black!3,draw=black!45,rounded corners=3pt]
    (4.55,-0.35) rectangle (7.5,6.3);
  \node[align=center,text width=2.8cm] at (6.0,5.85)
    {\textbf{Clang}\\\textbf{pinned version}};
  \fill[fzteal]   (4.75,4.96) rectangle (4.93,5.14);
  \fill[fzblue]   (4.75,2.21) rectangle (4.93,2.39);
  \fill[fzviolet] (4.75,0.56) rectangle (4.93,0.74);
  \node[align=left,text width=2.35cm,fzteal,anchor=north west] at (5.02,5.20)
    {\emph{oracle}\\the reference file compiles};
  \node[align=left,text width=2.35cm,fzblue,anchor=north west] at (5.02,2.45)
    {\emph{label}\\observed\\diagnostic identity};
  \node[align=left,text width=2.35cm,fzviolet,anchor=north west] at (5.02,0.80)
    {\emph{denominator}\\2{,}657 errors\\in scope};
  \node[ours,draw=fzteal,fill=fztealpale,line width=0.8pt] (a) at (1.95,5.55)
    {a source file that compiles};
  \node[ours] (b) at (1.95,4.15) {mutation sites with existing names and types};
  \node[ours] (c) at (1.95,2.75) {mutated source};
  \node[ours,draw=fzblue,fill=fzpale,line width=0.8pt] (d) at (1.95,1.35)
    {paired sources and observed diagnostics};
  \node[ours,draw=fzviolet,fill=fzvioletpale,line width=0.8pt] (e) at (1.95,0.05)
    {diagnostic\\coverage};
  \draw[flow] (a) -- node[right,inner sep=3pt,black!75] {parse} (b);
  \draw[flow] (b) -- node[right,inner sep=3pt,black!75] {mutate} (c);
  \draw[flow] (c) -- node[right,inner sep=3pt,black!75] {compile} (d);
  \draw[flow] (d) -- (e);
  \draw[act,fzteal]   (4.52,5.05) to[out=180,in=0] (3.58,5.55);
  \draw[act,fzblue]   (4.52,2.30) to[out=180,in=0] (3.58,1.35);
  \draw[act,fzviolet] (4.52,0.65) to[out=180,in=0] (3.58,0.05);
  \draw[-latex,line width=1.2pt,fzamber]
    (0.4,-0.3) -- (-0.45,-0.3) -- (-0.45,2.75) -- (0.35,2.75);
  \node[rotate=90,anchor=south,align=center,fzamber] at (-0.57,1.2)
    {coverage gaps guide\\operator development};
\end{tikzpicture}}
\caption{Coverage-directed data acquisition through construction. A pinned Clang version validates
  compiling origins, labels observed failures, and supplies the coverage
  denominator. Retained records pair each failing mutation with its origin.
  Uncovered diagnostic names guide subsequent operator development and source
  selection.}
\Description{A pipeline parses a compiling source into mutation sites, mutates the source, compiles it, and retains paired sources and diagnostics. Clang supplies the compilation oracle, diagnostic labels, and catalogue denominator. A feedback arrow connects coverage gaps to subsequent mutation development.}
\label{fig:method}
\end{figure}

The generator parses a compiling source, enumerates mutation sites, applies an
operator, and recompiles. It retains failing mutations with their origins and
observed diagnostics. This section
describes the compiler-backed labels, coverage denominator, and compilation
oracle shown in Figure~\ref{fig:method}, together with the compiling origin
and the locality constraint applied to mutations.

\subsection{Diagnostics as Labels}
\label{sec:overview:label}

Clang declares diagnostics by name, severity, and message template.
Rendered text includes program-specific details: the diagnostic shown for
\texttt{float} and \texttt{int} in Figure~\ref{fig:record} can report other type
pairs. Using message text as a label would split one diagnostic across those
pairs and across changes in wording.

A patch to Clang's diagnostic printer emits its internal identifier alongside
the rendered text. The verifier reads this identifier without message-template
matching. Because identifiers index a release-specific declaration order,
we pin the compiler, catalogue, and records to the same release,
\texttt{llvmorg-22.1.8}. Each record also stores diagnostic names and locations,
including multiple diagnostics where observed (\S\ref{sec:construction}).
Labels retain the compiler's diagnostic granularity.

\subsection{The Diagnostic Catalogue as a Denominator}
\label{sec:overview:denominator}

Clang's tables enumerate 3{,}891 errors, including both \texttt{Error} entries
and entries marked \texttt{DefaultError}.
Two subtractions give the denominator. Of these, 402 fall in excluded invocation
and infrastructure components: Driver, Frontend,
Serialization, InstallAPI, CrossTU and Refactoring. The component grouping is
the compiler's own; excluding these components is a scope decision for this
source-mutation study. A further 832 concern dialects and extensions this work
declares out of scope: OpenMP contributes 246, OpenACC 72, OpenCL 44, and the
rest are CUDA, HLSL, SYCL, Objective-C, Microsoft extensions and modules.
For context, directive-based GPU programming has been studied for stencil computation~\cite{DBLP:conf/iwomp/ShanAC24a} and distributed heterogeneous OpenMP offloading~\cite{DBLP:conf/sc/ShanAC25}; extension-specific diagnostics remain outside this denominator.
Dialect exclusions use keyword rules and LLM-assisted classification; they
define the study scope rather than a compiler-assigned partition. The 2{,}657 that remain are the
denominator of the release's error-coverage figures. Coverage is the number of
distinct in-scope diagnostic identities observed in retained records divided by
this denominator.

Subtracting observed identities from this catalogue supplies named gaps for
investigation (\S\ref{sec:generation}). Table~\ref{tab:coverage-accounting}
partitions initial and release coverage by regression-probe evidence.

\subsection{A Compiling Origin and a Compilation Oracle}
\label{sec:overview:oracle}

Every record has a reference repair without manual fix annotation: its
compiling origin. The origin supplies the reference source and the known
inverse of the mutation. The compiler acts as the oracle, checking a candidate
by rebuilding the complete translation unit under its recorded command. In
Figure~\ref{fig:record}, restoring division recovers the origin and passes this
check. Retaining both sources and the applied edits supports supervised repair
training, exact reference comparison, and inspection of alternative outputs.

\subsection{The Locality Constraint}
\label{sec:overview:invariant}

The locality constraint restricts the material operators introduce. An operator
may delete, reorder, or rewrite existing constructs and use language keywords
and punctuation, but inserted identifiers must come from the original file.
Rename and literal-typo operators have the explicit exceptions described below.
The restriction applies to inserted material rather than literal token-set
inclusion, because deletions can fuse existing tokens into a new identifier.

An inserted faulty fragment can yield a labelled failure whose repair merely
deletes the fragment. Our earlier generator often used such material.
Source-pair comparison finds identifiers absent from the origin in 74.3\%
of 3{,}000 predecessor records, versus 1.1\% for FuzzLang. The latter reflects
token fusion: deleting a parenthesis joins existing names. This comparison
uses source pairs because the predecessor does not record edits; a separate
audit of edits in 4{,}000 FuzzLang records finds no newly inserted identifiers.

Enforcement uses site-based operators and a release gate that
checks inserted material against identifiers in the origin. Checking insertions
avoids misclassifying token fusion or character deletion within an include name
as imported material. Two explicit exceptions account for 0.3\% of records:
half-finished renames, where creating a name is the modelled mistake, and
literal typos that lex as identifiers. These are counted separately.

Locality also makes generation depend on source constructs: mutating an
atomic operation requires one in the source. Selecting sources that supply
missing constructs is part of the generation loop (\S\ref{sec:generation}).

%% file: sections/construction.tex
\section{Fault Construction}
\label{sec:construction}

For exact reference restoration through a local edit, the permitted window
must contain the reference edits. We distinguish applied mutations from
observed diagnostics and bound the size of each fault.

\subsection{Locality of Evidence}
\label{sec:construction:locality}

Training and evaluation expose different source regions. Training surrounds
the reference edit span; evaluation surrounds the first stored diagnostic
(\S\ref{sec:eval:windows}). A diagnostic can be distant from its reference
repair, so compact edits alone do not ensure that evaluation permits exact
origin restoration. Alternative compilation repairs may still fit the window.

For composition, we require constituent faults to be at least three lines
apart and their edits to span at most fourteen lines. This limits edit spread
but does not bound the distance to the first diagnostic. In the 243 student
submissions of \S\ref{sec:background:dist}, reported errors lie a median of
5 lines apart in files of 21 lines at the median. Multi-site renames are not
subject to the composition bound. We measure reference-span containment in
the actual evaluation windows in Table~\ref{tab:window-containment}.

\subsection{Observed versus Intended Faults}
\label{sec:construction:observed}

An operator models a possible mistake in a construct. Compilation determines
whether that mutation produces a failure and which diagnostics are reported.
Records store observed diagnostic identities and locations. Composite records
filter reports to edited lines, so the stored first entry need not be the
compiler's first report. Intended targets and applied edits remain distinct
from these observations.

Using intended targets as labels would misidentify operators that produce a
different diagnostic (\S\ref{sec:generation:adjudication}). Likewise, an early
syntax error can prevent the parser from reaching later faults. A record built
from four edits may therefore yield one diagnostic; recording four
would misstate the diagnostic observations and could inflate coverage. The
stored mutation describes the constructed faults, while coverage counts only
reported diagnostics. Composite retention further requires multiple error
reports at edited lines (\S\ref{sec:construction:shapes}).

\subsection{Edit Bounds}
\label{sec:construction:bounds}

The release limits each fault to 160 characters, counting removed plus inserted
characters across its edits. For a composite, each constituent mutation is
bounded separately rather than summing over the record. For example, four
independent 30-character faults each satisfy the 160-character bound.

\subsection{Multi-Site and Multi-Fault Records}
\label{sec:construction:shapes}

We distinguish three record shapes according to the structure of the mutation
and repair. Section~\ref{sec:eval:shapes} evaluates how changing their training
proportions affects repair on each shape.

A fault at a single site is one mistake repaired in one place. A fault expressed
at several sites can arise from a name changed in its declaration and in some
but not all uses. Restoring consistency may require edits beyond the first
reported site.
Multi-fault records combine mutations that each cause a compilation failure
when applied separately. Their composition must pass the checks below; these
checks do not establish independent root causes in the combined program.

Multiple reported errors are common. Of DeepFix's 6{,}978 failing submissions,
4{,}672 report more than one error under the pinned compiler, and among those
the median is 4 errors and the largest 19; of the 243 submissions of
\S\ref{sec:background:dist}, 134 do. These observations motivate the
multi-diagnostic tasks in this study.

Composition rejects textual conflicts and candidates with fewer than two
error reports at edited lines (\S\ref{sec:dataset:composition}). Conflict
checks include zero-width insertions at shared edit boundaries, which ordinary
half-open interval overlap tests miss.

Caps on mixed pools should account for both diagnostic and repair shape. A
counterfactual cap of 60 per diagnostic, filled with one-site records first,
would retain only 149 of 19{,}450 multi-site records. The actual final merge
imposed no cap (\S\ref{sec:dataset:composition}).

%% file: sections/generation.tex
\section{Coverage-Directed Acquisition}
\label{sec:generation}

A diagnostic gap can reflect missing mutation operators, source constructs,
or compilation configurations. We investigated these gaps using compiler
trigger evidence. For each target, we compiled candidate mutations and
implemented a reusable operator from an observed trigger. Emitted diagnostic
identities measured coverage after each pass and guided subsequent operator
development and source selection.

\subsection{Measuring Reachability}
\label{sec:generation:reach}

We compiled Clang's regression suite with the instrumented compiler and indexed
each emitted diagnostic by identity and source location. The probe observed
3{,}677 diagnostic identifiers, including 2{,}290 error diagnostics. Applying
the study's scope retained 1{,}867 errors and excluded 423 dialect diagnostics.
No probe error belonged to an excluded invocation or infrastructure component.
These 1{,}867 demonstrated errors supplied targets for gap-directed development;
release coverage uses all 2{,}657 in-scope error diagnostics.

The probe supplied source lines for investigating each demonstrated trigger.
We used regression tests only to investigate triggers and generated dataset
records from compiling origins under the paired construction protocol
(\S\ref{sec:overview:oracle}).

\subsection{From Coverage Gaps to Operators}
\label{sec:generation:gaps}

The system indexes regression-test triggers, subtracts observed coverage,
and groups the remaining diagnostic names. A developer selects a gap, writes
a candidate mutation, and inspects its compiler-reported result before
implementing reusable applicability predicates. The system then enumerates
sites across source pools, applies the operator, compiles, and retains records
with observed labels. Thus, target choice and operator design are manual;
site enumeration, execution, coverage accounting, and release checks are
automated.

\subsection{Adjudication by the Compiler}
\label{sec:generation:adjudication}

Consider \texttt{class\_becomes\_final}. Its target is
\texttt{err\_\allowbreak class\_\allowbreak marked\_\allowbreak final\_\allowbreak used\_\allowbreak as\_\allowbreak base}. The trigger requires a class
definition and a derived class in the same translation unit. In a retained
LLVM record, inserting \texttt{final} after \texttt{StringRef} on line 55 of
\texttt{StringRef.h} triggers this diagnostic on line 864. The declaration is
\texttt{class LLVM\_GSL\_POINTER StringRef \{}: the AST locates the class name
despite the intervening macro, allowing a six-character insertion.

This target also illustrates why a compilation failure is insufficient to
confirm operator intent. Adding \texttt{final} to a tag reference or explicit
instantiation can produce a different diagnostic. The frozen operator's 85
records span 73 source files and five projects: 60 reach the intended
base-class diagnostic, while 25 report \texttt{err\_tag\_reference\_non\_tag}.
All contribute their observed labels, not the operator's intended target.
Checking definition sites and the text following the AST name span helps
distinguish eligible class declarations; compiler adjudication remains
necessary for the resulting candidates.

\subsection{Constructs Outside the Syntax Tree}
\label{sec:generation:pp}

The AST view used for mutation sites did not include preprocessing directives.
This initially left 98 preprocessor and pragma
diagnostics without corresponding sites. We added a second source view over
directive lines, exposing includes, guards, and pragmas for mutation alongside
AST sites. Errors in include names were particularly relevant: a mistyped include
was the most frequently produced diagnostic in the probed test suite.

\subsection{Severity and the Corpus}
\label{sec:generation:corpus}

Compilation flags determined which mutations constituted failures. For example,
printing a \texttt{double} through \texttt{\%d} produced a warning in source
pools without warning promotion. We introduced pool variants with
\texttt{-Werror=format} to make these mutations fail while preserving compiling
origins. Using this specific flag avoided promoting unrelated project warnings.

Under the locality constraint, operators depend on constructs already present
in their sources. We admitted 9{,}661 self-contained headers as additional
translation units, each with a compile command, and 6{,}261 source-and-standard
configurations. The latter comprised 2{,}131 configurations each under
\texttt{-std=c11} and \texttt{-std=c23}, and 1{,}999 under
\texttt{-std=c++20}. Screening established which source configurations compiled
before mutation. These pools supplied additional contexts for targeted
construction.

%% file: sections/implementation.tex
\section{Acquisition Results and Validation}
\label{sec:dataset}

We measure the acquired data by diagnostic coverage, record composition, and
compilation checks. These measurements concern the constructed pairs;
Section~\ref{sec:eval} studies their use in model training and evaluation.

We implemented site extraction through the compiler's C interface to the syntax
tree and a second view of preprocessor directives
(\S\ref{sec:generation:pp}). Generation and validation used an instrumented
Clang build~\cite{lattner2004llvm} at \texttt{llvmorg-22.1.8}, the same version
that supplied the diagnostic catalogue. Each retained record contains the
erroneous and corrected sources, observed diagnostics, and provenance linking
the mutation to its source and compile command. Generation rewrites an indexed
site, compiles the candidate, and records the observed diagnostic identities.

\subsection{Coverage Expansion}
\label{sec:dataset:denominator}

The final dataset covers 910 of the 2{,}657 in-scope error diagnostics (34.2\%),
including kinds beyond the regression probe's evidence
(Table~\ref{tab:coverage-accounting}).

Table~\ref{tab:coverage-accounting} compares initial and release coverage
under the fixed catalogue, partitioned by regression-probe evidence.

\begin{table}[t]
  \centering
  \small
  \caption{Diagnostic accounting under a fixed scope and probe. Initial counts
    describe the generated pool used to identify gaps; release counts describe
    retained records. Indented rows partition the preceding total.}
  \label{tab:coverage-accounting}
  \begin{tabular}{lrr}
    \toprule
    Diagnostic set & Initial & Release \\
    \midrule
    Declared errors & 3{,}891 & 3{,}891 \\
    Excluded from scope & 1{,}234 & 1{,}234 \\
    In scope & 2{,}657 & 2{,}657 \\
    \quad Demonstrated by probe & 1{,}867 & 1{,}867 \\
    \quad Not demonstrated by probe & 790 & 790 \\
    \midrule
    Covered & 694 & 910 \\
    \quad Demonstrated by probe & 674 & 878 \\
    \quad Not demonstrated by probe & 20 & 32 \\
    Uncovered & 1{,}963 & 1{,}747 \\
    \quad Demonstrated by probe & 1{,}193 & 989 \\
    \quad Not demonstrated by probe & 770 & 758 \\
    \bottomrule
  \end{tabular}
\end{table}

Compiler evidence helped turn coverage gaps into working candidates.
Gap-directed development reached new diagnostics in 13/40, 22/50, and 25/45
candidates across three batches, compared with 3/50 in a batch based on the
author's judgement of illegal C++ constructs. These development observations
informed operator selection; the batches used different targets.

The operator registry increased from 187 to 364, and the final dataset covered
216 more diagnostic kinds than the initial pool. Of this net increase, 204
were in the demonstrated set and 12 were outside it
(Table~\ref{tab:coverage-accounting}). Within the demonstrated set, 207 newly
covered kinds were offset by three initial kinds with no retained example in
the release. The comparison therefore counts final retained coverage rather
than cumulative diagnostic sightings.

The final 989 demonstrated gaps were dominated by diagnostics tied to particular
targets, builtins, and attributes. These gaps indicated which source declarations
and compilation configurations subsequent construction would require.

The number of records per diagnostic varies: 47 covered diagnostics have one
record, 97 have two to four, 67 have five to nine, and 699 have at least ten. The median is 60 records
per diagnostic. We count each identity once per record, so multiple reports of
the same kind do not inflate its frequency. The most frequent kind,
\texttt{err\_undeclared\_var\_use}, appears in 11{,}812 records (8.1\%).
The 47 singletons (5.2\% of covered kinds) each have only one example.
Diagnostic-specific training or evaluation sets must account for this limited
replication.

\subsection{Composition}
\label{sec:dataset:composition}

\begin{table*}[t]
  \centering
  \small
  \caption{Retained records by construction category and source provenance.
    Categories group implementation families, not diagnostic families:
    \texttt{statement} combines \texttt{statement} and \texttt{stmt};
    C struct syntax denotes \texttt{c}; other labels are unchanged.
    \texttt{composite} denotes combined mutations. Ops counts distinct constituent operators in
    each non-composite category. The two category blocks together and the
    source block each partition all 146{,}512 records.}
  \label{tab:inventory}
  \begin{minipage}[t]{0.32\textwidth}
    \vspace{0pt}
    \centering
    \begin{tabular}{lrr}
      \toprule
      Category & Ops & Records \\
      \midrule
      \texttt{access} & 5 & 403 \\
      \texttt{array} & 10 & 3{,}189 \\
      \texttt{attribute} & 6 & 208 \\
      C struct syntax & 1 & 74 \\
      \texttt{call} & 7 & 5{,}921 \\
      \texttt{class} & 47 & 4{,}621 \\
      \texttt{composite} & n/a & 35{,}187 \\
      \texttt{declaration} & 17 & 4{,}780 \\
      \texttt{delete} & 7 & 2{,}281 \\
      \texttt{enum} & 3 & 238 \\
      \texttt{format} & 1 & 847 \\
      \texttt{init} & 11 & 1{,}240 \\
      \texttt{lambda} & 1 & 131 \\
      \texttt{lex} & 4 & 1{,}226 \\
      \bottomrule
    \end{tabular}
  \end{minipage}
  \hfill
  \begin{minipage}[t]{0.32\textwidth}
    \vspace{0pt}
    \centering
    \begin{tabular}{lrr}
      \toprule
      Category & Ops & Records \\
      \midrule
      \texttt{literal} & 10 & 2{,}977 \\
      \texttt{member} & 15 & 2{,}528 \\
      \texttt{name} & 11 & 7{,}074 \\
      \texttt{namespace} & 3 & 162 \\
      \texttt{preprocessor} & 21 & 7{,}582 \\
      \texttt{qualifier} & 20 & 4{,}065 \\
      \texttt{specifier} & 14 & 2{,}999 \\
      \texttt{stale\_use} & 7 & 19{,}450 \\
      \texttt{statement} & 26 & 6{,}379 \\
      \texttt{storage} & 3 & 2{,}036 \\
      \texttt{sweep} & 5 & 957 \\
      \texttt{syntax} & 9 & 12{,}084 \\
      \texttt{template} & 56 & 4{,}655 \\
      \texttt{type} & 22 & 13{,}218 \\
      \midrule
      Total & 342 & 146{,}512 \\
      \bottomrule
    \end{tabular}
  \end{minipage}
  \hfill
  \begin{minipage}[t]{0.30\textwidth}
    \vspace{0pt}
    \centering
    \begin{tabular}{lr}
      \toprule
      Source & Records \\
      \midrule
      LLVM & 54{,}577 \\
      FFmpeg & 47{,}956 \\
      Introductory C & 31{,}129 \\
      protobuf & 4{,}023 \\
      DuckDB & 3{,}233 \\
      Abseil & 2{,}258 \\
      curl & 1{,}217 \\
      LevelDB & 677 \\
      spdlog & 578 \\
      libuv & 366 \\
      yaml-cpp & 212 \\
      fmt & 145 \\
      zlib & 77 \\
      json-c & 64 \\
      \midrule
      Total & 146{,}512 \\
      \bottomrule
    \end{tabular}
  \end{minipage}
\end{table*}

The release combines six validated generation passes into 146{,}512 pairs.
Their 147{,}327 input records share 815 IDs encoding the source, compilation
configuration, operator, and edits. Removing these repetitions preserves one
copy of each mutation record. Component-specific selection precedes the merge:
the 35{,}016-record base component, for example, caps each diagnostic at 60
records. The merged release has no additional cap.

Table~\ref{tab:inventory} reports the retained
records by construction category and source provenance. The erroneous sources
report 982 distinct Clang diagnostics. Of
those, 910 are error diagnostics in the pinned catalogue and are the coverage
reported above; the other 72 are warnings and extension diagnostics that a
record's own compile command makes fatal (\S\ref{sec:generation:corpus}).
These failures are retained but excluded from the coverage denominator. The records
carry 29 implementation-family labels, grouped into 28 display categories in
Table~\ref{tab:inventory}, and reference 342 distinct constituent
operators from the 364-operator registry. Constituent counts split composite
operator sequences into their individual names, so combining operators does
not count as implementing additional ones.

The release contains 7{,}873 unique source configurations and 7{,}681 source
paths. An operator is reused across a median of 97 source configurations;
310 of the 342 retained constituent operators appear in more than one project.

Sources include thirteen open-source C and C++ projects. An introductory
C corpus~\cite{orvalho2024cpack} contributes 31{,}129
records, 21.2\% of the release. Its
programs are whole translation units with a median of 32 lines, compared with
325 for project sources, so each record includes the complete source context.
We use this corpus for training and do not evaluate it as a separate population.
Table~\ref{tab:dataset}
partitions the release by the three repair shapes of
\S\ref{sec:construction:shapes}, which are reported separately because they are
different tasks.

\begin{table}[t]
  \small
  \caption{The release by repair shape. Diags counts the error diagnostics a
    shape reaches, so it does not sum. Edit and Spread are medians over a random
    sample of 2{,}629 records: characters differing between the two sides, and
    lines between the first and last change. Total-row medians are not reported.}
  \label{tab:dataset}
  \begin{tabular}{lrrrr}
    \toprule
    Repair shape & Records & Diags & Edit & Spread \\
                 &         &       & (chars) & (lines) \\
    \midrule
    One-site       &  91{,}875 & 900 &  6 & n/a \\
    Multi-site     &  19{,}450 & 138 & 36 &  15 \\
    Multi-fault    &  35{,}187 & 460 & 18 &   9 \\
    \midrule
    Total          & 146{,}512 & 910 & n/a & n/a \\
    \bottomrule
  \end{tabular}
\end{table}

The table uses an operational classification. Composition combines individually
failing mutations, then checks diagnostic reports at edited lines. Candidates
with fewer than two error reports at those lines are rejected before release.
All 35{,}187 retained composites report diagnostics at two or more distinct
lines, so the \texttt{composite} category and multi-fault row coincide.
The number of observed locations need not match the number of constituent mutations:
11{,}478 retained composites (32.6\%) have fewer diagnostic lines than
constituent mutations. The median is three diagnostic reports per composite. These counts describe
the compiler output after composition; constituent faults are not individually
tracked through that output.

Median repair size also differs by shape,
from 6 to 36 characters. Reporting each shape separately shows differences
that an aggregate weighted by the release's composition would obscure.

\subsection{Splits}
\label{sec:dataset:splits}

We split by provenance so that no source file or project appears on both
sides. We apply the split to the merged dataset, since independent
component splits can assign a shared project to opposite sides. The split holds out
4{,}235 records from projects reserved for evaluation, leaving 142{,}277 for
training; the diagnostic-held-out splits used in \S\ref{sec:eval:transfer} are
carved from the training side by the same procedure applied to diagnostics.

\subsection{Validation}

Independent recompilation confirmed both sides of the released pairs:
all checked origins compiled, all mutated sides failed, and every selected
diagnostic reappeared (Table~\ref{tab:component-recheck}). Every retained
origin had also compiled before release. The independent checker uses only
saved sources, commands, and IDs, covering all six generation components.

\begin{table}[t]
  \centering
  \small
  \setlength{\tabcolsep}{4pt}
  \caption{Independent recompilation by generation component. Pool counts
    precede the removal of 815 duplicate IDs. Diags counts sampled diagnostic
    strata within each component, not a disjoint partition. Every checked
    origin compiled, and every broken side emitted its selected numeric ID.
    Not first counts cases where another ID preceded it.}
  \label{tab:component-recheck}
  \begin{tabular}{lrrrr}
    \toprule
    Component & Pool & Checked & Diags & Not first \\
    \midrule
    astmut-v2 & 35{,}016 & 2{,}583 & 914 & 0 \\
    several-mistakes-v2 & 46{,}832 & 1{,}258 & 482 & 12 \\
    several-mistakes & 15{,}585 & 1{,}061 & 405 & 9 \\
    novice-v1 & 31{,}129 & 354 & 125 & 7 \\
    stale-uses & 17{,}870 & 331 & 135 & 0 \\
    format-strings & 895 & 9 & 3 & 0 \\
    \midrule
    Total & 147{,}327 & 5{,}596 & --- & 28 \\
    \bottomrule
  \end{tabular}
\end{table}

We sampled up to three records per diagnostic within each component using
seed-0 SHA-256 ordering of record IDs. This gives 5{,}596 checks of 5{,}563
released records (3.8\% of the release), with 33 checked in two components.
Sampling emphasises diagnostic breadth: the three format-string strata yield
nine checks among 895 records.

Every broken compilation returned a nonzero exit code and a parsed diagnostic,
with no timeouts. The selected ID appeared first in 5{,}568 checks and later
in 28. The check thus reproduces the selected diagnostic even when an earlier
report accompanies it.

\paragraph{Reproduction materials.} The implementation includes a 27-line
Clang diagnostic-printer patch, the operator registry, source-pool manifests,
per-record compilation commands, hashed release and cohort manifests, and
independent recompilation and coverage scripts. A corpus lock file records
source revisions and remotes; tarball sources are identified by checksums.
These materials specify the inputs and checks needed to rebuild the records.

%% file: sections/evaluation.tex
\section{Repair Use Case}
\label{sec:eval}

\paragraph{Setup.} We fine-tune Gemma-3-4B-it, an instruction-tuned model
with 4B parameters, using LoRA for one epoch at a learning rate of
$1\times10^{-4}$ and a sequence length of 2{,}048 tokens, on 4{,}000 records
except in the size study and the small count variation in
\S\ref{sec:eval:breadth}. Training takes the single
span from the first differing character to the last and adds eight source
lines on each side; files of at most 60 lines are shown in full. Before
sampling, we discard records with an edit span exceeding 2{,}000 characters,
a window exceeding 8{,}000 characters, or a window-plus-edit-JSON rendering
exceeding 1{,}888 tokens. This prefilter does not measure the full training
format: training preflight drops complete chat prompts plus rewritten-window
answers exceeding 2{,}048 tokens. Targets are never truncated; a round-trip
assertion checks reconstruction of the complete compiling origin.

Evaluation windows surround the first stored diagnostic with eight lines on
each side, without reference edit locations. Greedy decoding permits 512 new
tokens, with no retry or reranking. The response must be a JSON object with
one field containing the rewritten window. We splice it into the complete
erroneous translation unit and recompile under the recorded command.
Malformed responses fail; \emph{repair} means successful recompilation.
Exact paired (McNemar) tests compare the same instances; discordant counts
report failure-to-success and success-to-failure changes.

\subsection{Generalisation to Unseen Diagnostics}
\label{sec:eval:transfer}

Holding out diagnostic kinds tests repair on compiler labels absent from
training. We enforce this isolation at both diagnostic and source-file level.

We construct two such splits. The first holds out a random sample of
diagnostics. The second holds out whole diagnostic families, grouping names
that differ only in their final component. The random split leaves 226 of its
278 held-out diagnostics with such a sibling in training, often differing in a
single word of its message. The family split removes these name-defined
siblings. Both splits also exclude test source files from training.

A record is assigned using every diagnostic it reports. Records spanning both
sides are excluded to prevent leakage, removing 16\% of the pool. Test sets
contain one record per held-out diagnostic \emph{per repair shape}; selecting
by diagnostic alone would fill every slot with one-site records.

\begin{table}[t]
  \small
  \caption{Repair on diagnostics absent from training, over 406 instances for
    the random split and 508 for the family split. Untrained and Tuned count
    successful compilation repairs; tuning uses 4{,}000 records. Pairs are
    improved/regressed instances; $p$ is the exact paired test.}
  \label{tab:transfer}
  \begin{tabular}{lrrrr}
    \toprule
    Held out by & Untrained & Tuned & Pairs & $p$ \\
    \midrule
    diagnostic & 29 & 164 & 142/7  & $<$0.001 \\
    family     & 35 & 192 & 168/11 & $<$0.001 \\
    \bottomrule
  \end{tabular}
\end{table}

Table~\ref{tab:transfer} reports repair success on held-out diagnostics.
Success rises from 7.1\% to 40.4\% on the random split and
from 6.9\% to 37.8\% on the family split, with 168 programs improved against 11
regressed in the latter. Gains occur under both splits, including the one that
excludes name-defined siblings. The family-held-out improvement is reproduced
across training draws: redrawing the training set and retraining at two further
seeds gives
193 and 191 of 508 against the first seed's 192, discordant on 37 programs
against 36 and on 33 against 34. Aggregate success is therefore similar across
these three runs, despite differences in which instances they repair.

\paragraph{Reference agreement.} Of the first family-held-out run's 192 successful repairs,
148 (77.1\%) exactly reproduce the compiling origin, or 29.1\% of all 508
instances. We reconstruct the complete translation unit from the saved window
response and compare it with the origin character for character, including
whitespace and line endings. These matches restore the known reference; the
other 44 outputs differ from it and may include valid alternative repairs.

\subsection{Diagnostic Breadth at Matched Sampling Size}
\label{sec:eval:breadth}

Broader training coverage improves repair of unseen diagnostic families.
Across three paired seeds, Broad averages 186.7/508 repairs (36.7\%),
compared with k24's 142.7 (28.1\%); each paired comparison gives $p<0.001$.
Table~\ref{tab:breadth} reports the individual runs and supporting metrics.

We sample 4{,}000 records per arm and test on the same 508 family-held-out
instances. Sampling matches 3{,}796 one-site, 109 multi-site, and 95
multi-fault records, with 1{,}060 C and 2{,}940 C++ records.
Source-window character bins $[0,432)$, $[432,552)$, $[552,703)$, and
$[703,\infty)$ use pool quartiles and contain 711, 1{,}065, 1{,}217, and
1{,}007 records.
These counts precede training preflight, which drops 0--8 records per arm
($\leq$0.2\%), leaving 3{,}992--4{,}000. Post-drop shape counts differ by
at most five records from the targets; final losses are 0.023--0.028.
Table~\ref{tab:breadth} counts distinct first stored (primary) diagnostics.
The k24 rule, fixed before scoring, selects the 24 most frequent primary
diagnostics per language,
yielding 43 primary and 71 total diagnostic kinds. The k48 and k128 arms
also restrict coverage; Rand samples uniformly at random,
and Broad uses round-robin sampling. The restricted arms are designed
controls, not models of a natural error distribution. All five arms have
zero overlap with the family test's 331 diagnostic kinds, counting all reports.

\begin{table}[t]
  \centering
  \small
  \setlength{\tabcolsep}{2.6pt}
  \caption{Matched-sample breadth comparison on 508 family-held-out instances.
    Each arm samples 4{,}000 records. Diags counts primary diagnostics;
    Comp. counts compilation repairs, Exact complete origin restoration,
    JSON parseable responses, Same unchanged output windows, and Reach
    compilation repairs among 396 reference-span-contained instances.}
  \label{tab:breadth}
  \begin{tabular}{lrrrrrr}
    \toprule
    Arm / seed & Diags & Comp. & Exact & JSON & Same & Reach \\
    \midrule
    Untrained & --- & 35 & 0 & 440 & 6 & 32 \\
    k24 / 42 & 43 & 146 & 109 & 487 & 166 & 141 \\
    k24 / 43 & 43 & 149 & 105 & 485 & 164 & 145 \\
    k24 / 44 & 43 & 133 & 101 & 488 & 173 & 128 \\
    k48 / 42 & 84 & 158 & 114 & 489 & 144 & 153 \\
    k128 / 42 & 238 & 162 & 121 & 486 & 124 & 157 \\
    Rand / 42 & 456 & 174 & 133 & 490 & 133 & 169 \\
    Broad / 42 & 593 & 188 & 139 & 488 & 108 & 181 \\
    Broad / 43 & 593 & 183 & 140 & 489 & 109 & 177 \\
    Broad / 44 & 593 & 189 & 143 & 488 & 102 & 183 \\
    \bottomrule
  \end{tabular}
\end{table}

The seed-42 results rise with coverage for both compilation and exact
restoration. The clearest separation is between Broad and the coverage-limited
arms: Broad exceeds k48 ($p=0.0026$) and k128 ($p=0.008$). Random sampling
already covers 456 diagnostics and achieves 174 repairs, close to Broad's 188
($p=0.12$). Smaller increments also give weaker evidence: k24 versus k48
has $p=0.207$, and k48 versus k128 has $p=0.744$.
Across trained arms, JSON validity stays at 485 to 490 of 508. The repair gains
therefore accompany little change in parseability, while Broad returns fewer
windows unchanged than k24.

\subsection{Effect of Dataset Size}
\label{sec:eval:scale}

Nested training sets are scored on the same 508 family-held-out instances.
Round-robin diagnostic sampling yields 2--3\% multi-fault records, without
fixing shape proportions. Its 4{,}000-record arm repairs 188 instances,
versus 192 with stratified sampling (\S\ref{sec:eval:transfer}).

More training data improves repair, with diminishing gains per added record.
The 1{,}000-, 4{,}000-, and 16{,}000-record arms repair 151, 188, and 222
instances, against 35 untrained. Each increase is significant ($p<0.001$;
improved/regressed: 130/14, 66/29, 58/24). Adding 3{,}000 records after the
first 1{,}000 gains 37 repairs; adding a further 12{,}000 gains 34.
Final training losses are 0.043, 0.027, and 0.018.

\subsection{Composition of the Training Set}
\label{sec:eval:shapes}

We vary repair-shape proportions in four 4,000-record multi-fault (MF)
arms: MF-0, MF-35, MF-70, and MF-100 contain 0, 35, 70, and 100\%
multi-fault records. Source pool, seed, rendering, model, and training schedule
are fixed. All arms use the same 508 family-held-out instances: 330 one-site,
132 multi-fault, and 46 multi-site.

\begin{figure}[t]
\centering
\begin{tikzpicture}[x=0.93cm,y=1cm,font=\footnotesize]
  \foreach \ox in {0,4.35} {
    \draw[very thick,fzblue] (\ox,4.05) -- (\ox+0.4,4.05);
    \node[right,inner sep=3pt] at (\ox+0.42,4.05) {one-site};
    \draw[very thick,densely dashed,fzamber] (\ox,3.62) -- (\ox+0.4,3.62);
  }
  \node[right,inner sep=3pt] at (0.42,3.62) {multi-fault};
  \node[right,inner sep=3pt] at (4.77,3.62) {multi-site};
  \foreach \ox in {0,4.35} {
    \draw (\ox,0) -- (\ox+3.4,0);
    \draw[->] (\ox,0) -- (\ox,3.35);
    \foreach \y in {0,1.2,2.4} { \draw[black!12] (\ox,\y) -- (\ox+3.35,\y); }
    \foreach \y/\l in {0/0, 1.2/20, 2.4/40} {
      \draw (\ox,\y) -- (\ox-0.08,\y) node[left,inner sep=2pt] {\l};
    }
  }
  \foreach \x/\l in {0/0, 1.12/35, 2.24/70, 3.2/100} {
    \draw (\x,0) -- (\x,-0.08) node[below,inner sep=2pt] {\l};
  }
  \foreach \x/\l in {0/0, 1.12/35, 2.208/69, 3.2/100} {
    \draw (4.35+\x,0) -- (4.35+\x,-0.08) node[below,inner sep=2pt] {\l};
  }
  \node[rotate=90,anchor=south] at (-0.68,1.7) {\% of that shape repaired};
  \node[below,align=center] at (1.6,-0.42) {(a) MF training share (\%)};
  \draw[very thick,fzblue] (0,2.820) -- (1.12,2.838) -- (2.24,2.616) -- (3.2,2.256);
  \draw[very thick,densely dashed,fzamber] (0,0.588) -- (1.12,1.092) -- (2.24,1.092) -- (3.2,1.410);
  \foreach \p in {(0,2.820),(1.12,2.838),(2.24,2.616),(3.2,2.256)} { \fill[fzblue] \p circle (1.6pt); }
  \foreach \p in {(0,0.588),(1.12,1.092),(2.24,1.092),(3.2,1.410)} { \fill[fzamber] \p circle (1.6pt); }
  \node[below,align=center] at (5.95,-0.42) {(b) MS training share (\%)};
  \draw[very thick,fzblue] (4.35,2.910) -- (5.47,2.508) -- (6.558,2.202);
  \draw[very thick,densely dashed,fzamber] (4.35,0.660) -- (5.47,1.278) -- (6.558,1.560);
  \foreach \p in {(4.35,2.910),(5.47,2.508),(6.558,2.202)} { \fill[fzblue] \p circle (1.6pt); }
  \foreach \p in {(4.35,0.660),(5.47,1.278),(6.558,1.560)} { \fill[fzamber] \p circle (1.6pt); }
\end{tikzpicture}
\caption{Repair by test shape against training-set composition, MF in (a) and
  MS in (b). Both panels share a scale; (b) stops at 69\%, the most the pool
  supplies. Solid curves use 330 one-site instances; dashed curves use 132 multi-fault
  instances in (a) and 300 multi-site instances in (b). Untrained success is
  27/330 (8.2\%), 5/132 (3.8\%), and 8/300 (2.7\%), respectively.}
\Description{Two panels show repair percentage versus training composition on common axis scales. Increasing the multi-fault share from zero to 100 percent increases multi-fault repair from 9.8 to 23.5 percent while reducing one-site repair from 47.0 to 37.6 percent. Increasing the multi-site share from zero to 69 percent increases multi-site repair from 11 to 26 percent while reducing one-site repair from 48.5 to 36.7 percent.}
\label{fig:shapes}
\end{figure}
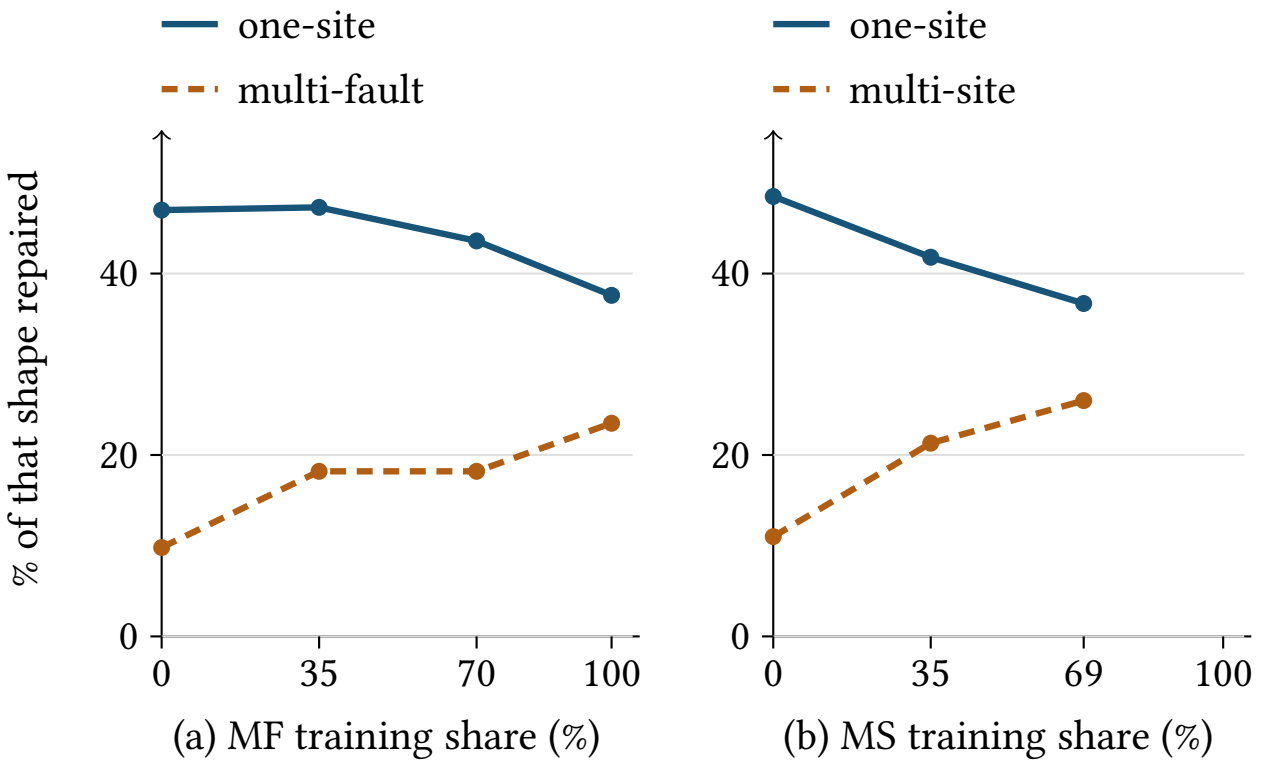

Increasing the multi-fault share trades one-site success for multi-fault
repair, which rises from 13/132 at MF-0 to 31/132 at MF-100
(Figure~\ref{fig:shapes}(a)). Each comparison with MF-0 is significant:
$p=0.013$, $p=0.019$, and $p<0.001$ for MF-35, MF-70, and MF-100.
One-site repair falls from 155/330 to 124/330 (MF-100 versus MF-35:
$p<0.001$). MF-0, MF-35, and MF-70 cover 591--593 diagnostic kinds;
MF-100 covers 149.

\paragraph{Multi-site composition.} The MF arms contain 113, 76, 36, and zero
multi-site records. A separate 4,000-record series varies the multi-site share
at 0, 35, and 69\% (MS-0, MS-35, MS-69), excluding multi-fault records before
sampling. We expand the 46-instance multi-site cohort to 300 records by
round-robin sampling over its 27 diagnostics, capped at 40 records per
diagnostic, from source files excluded from all MS training arms.

Multi-site repair rises from 8/300 untrained to 33, 64, and 78
(Figure~\ref{fig:shapes}(b)); successive comparisons give $p<0.001$,
$p<0.001$, and $p=0.020$. Overall success on the 508-instance set falls
at each step (MS-0 versus MS-69: $p<0.001$). Diagnostic coverage remains
585--591 kinds across these arms.

Test composition changes which mixture performs best. On the 508-instance
set, which is 65\% one-site, MF-35 and MS-0 lead their series; on the targeted
shapes, MF-100 and MS-69 lead. Some gains cross shape boundaries: MF-35
repairs 59 multi-site instances versus MF-0's 45 ($p=0.016$), while using
fewer multi-site training records.

\subsection{Generalisation Across Projects}
\label{sec:eval:project}

The release split excludes protobuf and yaml-cpp from training
(\S\ref{sec:dataset:splits}). We sample 500 records stratified by project
and language, covering 232 diagnostic kinds. Median file length is 311 lines
(ninetieth percentile: 1{,}695), versus 21 for the student submissions
(\S\ref{sec:construction:locality}). Repair rises from
48 of 500 untrained to 228, improving 187 programs against 7 regressed
($p<0.001$).

Of 151 constituent operators in this test, 120 occur in the sampled
4{,}000-record training set; composite sequences are split into constituent
names. This measures project transfer with substantial operator overlap.

\paragraph{Breadth under project transfer.} Broad also improves mean project
repair, from k24's 38.9\% to 45.1\%. The difference has the same direction
in all three seeds, reaching significance in two ($p=0.056$,
$8.5\times10^{-4}$, and $1.4\times10^{-5}$; improved/regressed:
54/35, 60/28, and 67/25). Exact restoration improves in each paired run
(Table~\ref{tab:project-breadth}).

The intermediate arms are closer on this test. At seed 42, Rand repairs 227
instances versus Broad's 225 ($p=0.914$); the k48 and k128 comparisons with
Broad give $p=0.219$ and $p=0.464$. This project holdout permits familiar
diagnostics in new codebases: the seed-42 training arms overlap with 49 to
138 of its 232 diagnostic kinds.

\begin{table}[t]
  \centering
  \small
  \setlength{\tabcolsep}{2.8pt}
  \caption{Breadth arms on 500 project-held-out instances.
    Seen reports seed-42 overlap with the test's 232 kinds, counting all
    diagnostic reports rather than primary ones. Other counts follow
    Table~\ref{tab:breadth}.}
  \label{tab:project-breadth}
  \begin{tabular}{lrrrrr}
    \toprule
    Arm / seed & Seen & Comp. & Exact & JSON & Same \\
    \midrule
    Untrained & --- & 48 & 2 & 435 & 5 \\
    k24 / 42 & 49 & 206 & 145 & 472 & 157 \\
    k24 / 43 & --- & 191 & 144 & 465 & 140 \\
    k24 / 44 & --- & 187 & 139 & 473 & 152 \\
    k48 / 42 & 59 & 213 & 163 & 472 & 128 \\
    k128 / 42 & 98 & 218 & 155 & 473 & 120 \\
    Rand / 42 & 131 & 227 & 159 & 473 & 105 \\
    Broad / 42 & 138 & 225 & 161 & 467 & 106 \\
    Broad / 43 & --- & 223 & 160 & 470 & 109 \\
    Broad / 44 & --- & 229 & 164 & 472 & 95 \\
    \bottomrule
  \end{tabular}
\end{table}
\subsection{Repair Windows}
\paragraph{Diagnostic locations.} Recompiling all 1{,}308 test instances
confirmed that the stored first ID matches the compiler's first ID in 502/508
family instances and all 800 multi-site/project instances. Both ID and line
match in 501/508 and 800/800, respectively. The actual first report lies inside
the evaluation window in 1{,}307/1{,}308 cases; the exception differs by 20
lines. None of the 28 component-audit first-ID disagreements occurs in these
test sets.

\paragraph{Reference-span containment.}
\label{sec:eval:windows}
Table~\ref{tab:window-containment} checks whether the complete reference edit
span lies inside the evaluation window. Exact origin restoration requires this containment. We stratify the fixed
predictions below; main results use the full test sets.

\begin{table}[t]
  \centering
  \small
  \caption{Reference-span containment in diagnostic-centred evaluation windows.
    Indented rows partition the family set. Outside means exact origin
    restoration is impossible through the permitted edit; alternative
    compilation repairs may still exist.}
  \label{tab:window-containment}
  \begin{tabular}{lrrr}
    \toprule
    Test set & Instances & Inside & Outside \\
    \midrule
    Family & 508 & 396 & 112 \\
    \quad One-site & 330 & 300 & 30 \\
    \quad Multi-fault & 132 & 85 & 47 \\
    \quad Multi-site & 46 & 11 & 35 \\
    Multi-site benchmark & 300 & 71 & 229 \\
    Project & 500 & 399 & 101 \\
    \bottomrule
  \end{tabular}
\end{table}

On the 396 family instances with contained references, the main tuned model
repairs 187 (47.2\%), against 32 (8.1\%) untrained; outside, the counts are
5 and 3 of 112. All 148 exact origin matches are in the contained subset.
On the 300-instance multi-site benchmark, MS-69 repairs 45 of 71 contained
instances (63.4\%), against 3 untrained, and 33 of 229 outside, against 5.
The 512-token output budget is shorter than a verbatim input-window copy
for 15/508, 8/300, and 21/500 instances, respectively; a successful rewrite
can be shorter.

The breadth result also holds within the 396 contained-reference instances
(Table~\ref{tab:breadth}). Broad repairs 181, 177, and 183, compared with
k24's 141, 145, and 128 across seeds 42 to 44. All three paired comparisons
remain significant ($p=3.7\times10^{-5}$, $8.5\times10^{-4}$, and
$9.4\times10^{-8}$; improved/regressed: 66/26, 60/28, and 81/26).

%% file: sections/limitations.tex
\section{Limitations}
\label{sec:limitations}

FuzzLang targets diagnostic gaps in a specified compiler, so its population
reflects the Clang catalogue and the source constructs available to the
generator. Coverage counts compiler labels; a fault may trigger several
labels, and an early error may mask later ones. The results apply to the
declared C/C++ scope and Clang release \texttt{llvmorg-22.1.8}. Extending them
to other compilers requires corresponding catalogues and mutation sites.
The locality constraint keeps mutations connected to existing code, but
natural developer errors may have different frequencies and repair patterns.

Repair success here means compilation. Changing behaviour or deleting a
failing construct can also produce a compiling program. The 148 exact origin
matches in the family experiment establish reference restoration for those
outputs; assessing the remaining repairs requires semantic evaluation.
The local-window interface also shapes the task: training centres on reference
edits, while evaluation centres on diagnostics. Containment varies by repair
shape (Table~\ref{tab:window-containment}), and even long project files supply
local model inputs. Evaluating wider windows would require a separate experiment.

The repair study uses one 4B model and constructed holdouts. Family isolation
removes name-defined siblings and shared files while retaining some related
operators and repair patterns; the random and family splits contain different
instances. The breadth comparison tests sampled training distributions:
diagnostic frequency and source context can change alongside coverage, and
training preflight removes up to eight records. Three seeds repeat the endpoints;
the intermediate arms use one. These experiments assess the downstream value
of the data. Comparing acquisition costs would require a matched-budget study.

Training size and shape also affect what the learner sees. Larger sets incur
more optimisation steps, while shape sampling changes token counts and
diagnostic frequencies. MF-100 covers 149 kinds versus 591 to 593 in the other
MF arms; the MS arms cover 585 to 591, and their targeted benchmark spans
27 diagnostics. The shape results therefore apply to these mixtures and test
populations.

%% file: sections/related.tex
\section{Related Work}
\label{sec:related}

\subsection{Compilation-Error Corpora}

Collected failures provide evidence of errors that programmers encounter.
DeepFix evaluates compilation repair on failing introductory C
submissions~\cite{gupta2017deepfix}; TRACER pairs failing submissions with
subsequent accepted versions~\cite{ahmed2018tracer}; TEGCER derives 212
error-repair classes from approximately 15{,}000 aligned
pairs~\cite{ahmed2019tegcer}; and C-Pack-IPAs releases correct and incorrect
student submissions~\cite{orvalho2024cpack}. Other sources capture professional
development: DeepDelta learns from Google's Java build failures and reports
results for two prevalent error classes~\cite{mesbah2019deepdelta}.
ComBench mines C/C++ failures from repository CI histories and reproduces
failed builds and successful developer patches~\cite{li2026combench}. Its
repository-level tasks capture natural failures and build context; FuzzLang's
local tasks provide controlled diagnostic and repair-shape selection.

\subsection{Compiler-Guided Repair}

TransRepair constructs 1{,}821{,}275 erroneous C programs using a taxonomy of
5 error types and 74 subtypes~\cite{li2022transrepair}. It perturbs student C programs from DeepFix. FuzzLang uses observed
compiler identities and catalogue gaps to direct acquisition in C and C++
project contexts. Taxonomy categories and diagnostic identities differ: an
argument-count perturbation can reach distinct too-few or too-many argument
diagnostics.

DrRepair connects diagnostic and program symbols, pre-training on synthetic
corruptions~\cite{yasunaga2020drrepair}. FuzzLang directs construction with
a diagnostic catalogue and locality constraint.

Break-It-Fix-It learns corruptions from real broken code and retains failures
using a compiler critic~\cite{yasunaga2021bifi}. Learning an observed error
distribution complements FuzzLang's objective of supplying specified kinds
whose natural examples may be sparse.

\subsection{Mutation Testing and Fault Injection}

Mutation testing changes programs to assess test-suite fault
detection~\cite{demillo1978hints,jia2011mutation}, typically discarding mutants
that fail compilation. FuzzLang instead retains those failures with diagnostic
labels and the compiling source as a reference.
Fault injection also addresses runtime data errors: LCFI injects lossy-compression errors to study their propagation in HPC programs~\cite{DBLP:conf/bigdataconf/ShanSTLT20}, whereas FuzzLang constructs source mutations that fail compilation.

SemSeed instantiates bug patterns with local identifiers and
literals~\cite{patra2021semseed}, a restriction similar to our locality
constraint. FuzzLang
uses the compiler catalogue to direct the construction of compilation errors
in existing source contexts.

\subsection{Compiler Testing}

Csmith generates defined-behaviour C programs for differential
testing~\cite{yang2011csmith}; equivalence modulo inputs preserves behaviour
for selected inputs~\cite{le2014emi}; YARPGen targets
optimisers~\cite{livinskii2020yarpgen}. These methods investigate compiler
behaviour. FuzzLang instead uses the compiler to validate deliberately failing
mutations. Regression tests supply trigger evidence, while records come from
separate compiling origins.

\subsection{Synthetic Data and Semantic Evaluation}

OSS-Instruct prompts a model with code fragments to generate instruction
data~\cite{wei2024magicoder}. CCrepairBench targets documented compiler errors
with generated C++ snippets, checks diagnostic matches with an LLM, and
combines compilation with a semantic judge for repair
evaluation~\cite{sun2025ccrepairbench}. FuzzLang uses compiler identities for labels and compiling origins for
references. Exact-reference checks (\S\ref{sec:eval:transfer}) complement
compilation, but do not replace semantic evaluation.

%% file: sections/conclusion.tex
\section{Conclusion}
\label{sec:conclusion}

\textsc{FuzzLang} directs source mutation toward named diagnostic gaps,
using the compiler for labels and validation. Operator and source-context
development expanded coverage from 694 to 910 in-scope diagnostics,
yielding 146{,}512 pairs with recorded edits and provenance.
Matched sampling shows repair gains on unseen diagnostic families across
three seeds, with project-transfer gains significant in two. Shape mixtures
expose task-specific tradeoffs.